\documentclass[trackchanges,twocolumn]{aastex701}

\begin{document}

\title{ The Mass Distributions and Metallicity Dependence of Sub-Neptunes and Super-Earths}

\correspondingauthor{Di-Chang Chen}
\email{chendch28@mail.sysu.edu.cn} 

\author[orcid=0000-0003-0707-3213,sname='Chen']{Di-Chang Chen}
\affiliation{School of Physics and Astronomy, Sun Yat-sen University, Zhuhai 519082, China}
\affiliation{CSST Science Center for the Guangdong-Hong Kong-Macau Great Bay Area, Sun Yat-sen University, Zhuhai 519082, China}
\email{chendch28@mail.sysu.edu.cn}  

\author[orcid=0000-0002-8958-0683]{Fei Dai}
\affiliation{Institute for Astronomy, University of Hawai'i, Honolulu, HI 96822, USA}
\email{fdai@hawaii.edu}


\author[0000-0002-0378-2023]{Bo Ma}
\affiliation{School of Physics and Astronomy, Sun Yat-sen University, Zhuhai 519082, China}
\affiliation{CSST Science Center for the Guangdong-Hong Kong-Macau Great Bay Area, Sun Yat-sen University, Zhuhai 519082, China}
\email{mabo8@mail.sysu.edu.cn}

\author[0000-0002-9442-137X]{Shang-Fei Liu}
\affiliation{School of Physics and Astronomy, Sun Yat-sen University, Zhuhai 519082, China}
\affiliation{CSST Science Center for the Guangdong-Hong Kong-Macau Great Bay Area, Sun Yat-sen University, Zhuhai 519082, China}
\email{liushangfei@mail.sysu.edu.cn}

\author[0000-0003-0454-7890]{Cong Yu}
\affiliation{School of Physics and Astronomy, Sun Yat-sen University, Zhuhai 519082, China}
\affiliation{CSST Science Center for the Guangdong-Hong Kong-Macau Great Bay Area, Sun Yat-sen University, Zhuhai 519082, China}
\email{yucong@mail.sysu.edu.cn}

\begin{abstract}
The origin of the radius valley separating rocky super-Earths from lower-density sub-Neptunes remains a central question in planet formation. 
It is still unclear whether planets on either side of the radius valley exhibit distinct mass distributions and how their masses depend on stellar metallicity.
We compile a sample of 65 planets with reliable masses from radial velocity (RV) measurements and the stellar parameters are extracted from the SWEET-Cat homogeneous sample. 
We find that sub-Neptunes have systematically higher characteristic planet-to-star mass ratios ($12.1^{+0.8}_{-0.8} \, \frac{M_\oplus}{M_\odot}$) than super-Earths ($6.4^{+0.6}_{-0.5} \, \frac{M_\oplus}{M_\odot}$) at a significance of $\sim 4.5 \, \sigma$, after accounting for the dependence on stellar metallicity.
Our analyses also reveal tentative evidence for a positive correlation between the stellar metallicity and the planet-to-star mass ratios of sub-Neptunes, with a confidence level of $\sim 3.1 \, \sigma$. 
In a conservative robustness test that simultaneously excludes hot Neptunes and potentially problematic planets, the statistical significances of the characteristic mass difference and the mass–metallicity correlation reduce to $\sim 3.0 \, \sigma$ and $\sim 1.7 \,\sigma$, indicating that larger samples are needed to better constrain these findings.
The systematically higher characteristic masses of sub-Neptunes, together with the tentative mass–metallicity trend,  suggest that they may represent stalled giant-planet cores whose runaway gas accretion was interrupted or the products of giant impacts.
\end{abstract}

\section{Introduction}
\label{sec.intro}

The Kepler mission has revealed that planets with sizes between those of Earth and Neptune are common in the Galaxy \citep{2010Sci...327..977B,2013PNAS..11019273P}, with $\sim 30\%–50\%$ of Sun-like stars hosting at least one such planet in inner orbits \citep{2018ApJ...860..101Z}. 
Statistical studies have further uncovered a deficit of planets near $\sim 1.9 R_\oplus$, commonly referred to as the radius valley, which separates compact rocky super-Earths from lower-density sub-Neptunes \citep{2013ApJ...775..105O,2017AJ....154..109F}.

Several theoretical scenarios have been proposed to explain the origin of the radius valley.
Some studies assume that sub-Neptunes are born with primordial H/He envelopes and that the valley is caused by atmospheric mass loss driven either by stellar irradiation \citep[photoevaporation;][]{2013ApJ...775..105O,2017ApJ...847...29O,2018ApJ...853..163J} or by the cooling luminosity of the planetary core \citep[core-powered mass loss;][]{2016ApJ...825...29G,2018MNRAS.476..759G}. 
Alternatively, other studies suggest that sub-Neptunes are intrinsically volatile-rich planets containing substantial amounts of water, ice, and other volatiles, in which case the radius valley arises naturally from planet formation and orbital migration processes \citep{2019PNAS..116.9723Z,2020A&A...643L...1V,2021ApJ...908...32L,2024NatAs...8..463B}.
Numerous observational studies have investigated how the radius valley depends on planetary and stellar properties, such as orbital period, outer companions, stellar mass, metallicity, and age \citep{2018MNRAS.479.4786V,2018MNRAS.480.2206O,2020AJ....160..108B,2022AJ....163..249C,2024A&A...687A..25C,2026ApJ..1002L..42C}. 
However, current observational constraints remain insufficient to conclusively discriminate among these competing models or to determine whether planets on the two sides of the radius valley share a common formation and migration history.

Characterizing whether and how sub-Neptunes and super-Earths exhibit distinct mass distributions, and how these distributions depend on stellar metallicity, can provide crucial new clues.
If both populations formed predominantly in situ, they would be expected to have broadly similar masses since the mass contained in a gas envelope is generally small.
Furthermore, numerical simulations predict no (significant) dependence of planetary mass on stellar metallicity \citep{2014A&A...572A..35L,2025ApJ...985....7P}. 
In contrast, if sub-Neptunes are formed outward and subsequently migrated inward, they are naturally expected to be more massive than super-Earths. 
In this scenario, metal-rich disks, with their larger solid reservoirs, can promote more rapid planetary growth and migration, leading to a positive correlation between the masses and densities of sub-Neptunes and stellar metallicity \citep{2023EPJP..138..181E,2023ApJ...952L..20C,2024NatAs...8..463B,2025A&A...701A..94C}.
{ More recently, \cite{2026NatAs.tmp..239M} proposed that giant impacts can promote the retention of primordial atmospheres by increasing planetary gravitational binding energy, favoring the formation of more massive sub-Neptunes, while smaller planets without such impacts are more likely to lose their primordial atmospheres and become Super-Earths. 
In this scenario, sub-Neptunes will possess systematically more massive rocky interiors than super-Earths.}

In this work, we thus investigate the distributions of directly measured planet masses based on radial-velocity (RV) observations (rather than masses inferred from empirical mass–radius relations) for sub-Neptunes and super-Earths, and examine their dependence on stellar metallicity, aiming to help constrain their formation and migration histories.
In Section \ref{sec.sample}, we describe how we collect the planetary sample.
In Section \ref{sec.results.Observation}, we compare their mass distributions and quantitatively determine the relations between planetary mass and stellar metallicity.
Finally, Section \ref{sec.dis.sum} summarizes our main results and discusses their implications.

\section{Sample}
\label{sec.sample}
We initialize our stellar sample from the confirmed planet catalogue based on the NASA exoplanet archive (hereafter as NEA; https://exoplanetarchive.ipac.caltech.edu/).
Stellar parameters provided in the NEA are sourced from inconsistent heterogeneous datasets.
Therefore, to ensure homogeneous stellar parameter calibrations, we adopt the updated stellar parameters (e.g., effective temperatures, metallicities, surface gravities, masses, radii) from the SWEET-Cat database \citep[https://sweetcat.iastro.pt;][]{2013A&A...556A.150S,2021A&A...656A..53S,2024A&A...691A..53S}.
This database currently contains 4369 planet host stars across main-sequence and evolved evolutionary regimes.
Among them, 1264 stars possess homogeneously determined stellar parameters. 
Such a consistently calibrated stellar sample is well suited for investigating correlations linking stellar metallicity to planetary mass.
Thus, we cross-match the confirmed planet the SWEET-Cat database with homogeneously determined parameters.
We then excluded potential binaries by eliminating stars with known binaries (NEA $\rm sy\_snum>1$) or Gaia DR3 renormalized unit-weight
error (RUWE) $>1.2$ \citep{2023A&A...674A..34G}.
To avoid the influence of the stellar evolutionary stage, we restricted our sample by excluding giant stars with $\log_{10} \frac{R_*}{R_\odot}>0.00035*(T_{\rm eff}-4500)+0.15$ according to \cite{2017AJ....154..109F}.

For the planetary sample, to ensure the reliability of the mass and radius measurements, we retained only those with {confirmed transits across their host stars (NEA $\rm tran\_flag = 1$)} and relative mass uncertainties smaller than $1/3$.
Besides, for the determination of planetary masses, most of the selected planets were derived from RV measurements, we therefore retain only the planets whose masses are determined from RV measurements.
Nevertheless, the current sample is still inhomogeneous.
The RV measurements used to determine planetary masses were obtained from multiple instruments, e.g., HIRES, HARPS, HARPS-N, ESPRESSO, and MAROON-X, with varying precision and detection limits.
To minimize instrumental systematics and avoid potential selection effects, we therefore further restrict our analysis to planets with mass measurements using RV data from HIRES, HARPS, and HARPS-N, since these datasets primarily target Sun-like stars (consistent with our selection criteria), and exhibit comparable RV measurement uncertainties (typically of $1–2$ $\rm m \ s^{-1}$).
In contrast, ESPRESSO reaches substantially higher precision ($\sim 0.1–0.3 \rm m \ s^{-1}$), and MAROON-X mainly target M dwarfs.

The derived planetary radii and masses depend on the adopted stellar parameters. 
To ensure consistency across the planetary sample, we therefore rescaled the published planetary radii and masses using the stellar parameters adopted in the original studies. 
Specifically, for transiting planets with masses measured from radial-velocity (RV) data, the planetary radii and masses were recalculated as follows: 
\begin{equation}
    R_{\rm p} = R^{\rm lit}_{\rm p}*\frac{R^{\rm SWEET}_*}{R^{lit}_*},
\end{equation}
\begin{equation}
    M_{\rm p} = M^{\rm lit}_{\rm p}*(\frac{M^{\rm SWEET}_*}{M^{\rm lit}_*})^{2/3}.
\end{equation}
Here, the subscript `$_*$' and `p' denotes stellar and planet parameters, while `lit' and `SWEET' denote the values adopted from the original literature and those reported in SWEET-Cat, respectively.
The uncertainties of $R_{\rm p}$ and $M_{\rm p}$ were propagated using standard error-propagation formula.
{We also examined the rescaled planetary parameters and found that some systems (i.e., TOI-836, HD 260655, TOI-544) could lead to changes in planet classification or yield physically implausible values. 
This is primarily because the stellar radii in SWEET-Cat differ substantially from those reported in the original literature, whereas the stellar masses are generally consistent.
Therefore, rather than applying potentially problematic rescaling, we retain the self-consistent planetary/stellar mass and radius reported in the original discovery paper. 
Stellar metallicities are uniformly taken from SWEET-Cat for our analysis.
To assess the potential impact of these parameter inconsistencies on our results, we exclude these planets and perform an additional robustness test in Section \ref{sec.Robusttest}.
}

We then kept planets with radii between $1-4 R_\oplus$ since we mainly focus on the investigation of small planets.
We also excluded ultra–short-period planets (USPs, planets with orbital period less than 1 day) because they are relatively rare and likely to be formed differently \citep{2018NewAR..83...37W}.
Previous works have shown that the radius valley is centered at $\sim 1.9 \pm 0.2 R_\oplus$ \citep{2017ApJ...847...29O,2017AJ....154..109F}.
Its location is not fixed, but varies with both stellar mass 
\citep{2020AJ....160..108B} and planetary orbital period \citep{2018MNRAS.479.4786V,2024MNRAS.531.3698H}, which can be characterized as:
\begin{equation}
    R^{\rm valley} = R_{\rm valley}^0
    \left(\frac{M_*}{M_\odot}\right)^h
    \left(\frac{P}{\rm 10 days}\right)^g,
\label{eqValley}
\end{equation}
where $h$ and $g$ are the corresponding slopes, which are adopted as {$0.26^{+0.21}_{-0.16}$} and $-0.09^{+0.02}_{-0.03}$ \citep{2020AJ....160..108B,2021ARA&A..59..291Z,2024MNRAS.531.3698H}, respectively.
{$R_{\rm valley}^0$ is taken as $1.9 \,R_\oplus$.} 
Thus, planets (or candidates) with radii above/below the radius valley are classified as sub-Neptunes/super-Earths.

\begin{table}[!t]
\renewcommand\arraystretch{1.25}
\centering
\caption{Rundown of the Sample Selection}
{\footnotesize
\label{tab:sampleprocedure}
\linespread{1.8}
\begin{tabular}{l|cc} \hline
Selection criteria & $N_{\rm s}$ & $N_{\rm p}$ \\\hline
Confirmed planets & 4687 & 6255 \\
SWEET-Cat homogenous sample & 1119 & 1580 \\
Excluding binaries  & 843 & 1182 \\
{Excluding giant stars} & 731 & 1054 \\
Relative uncertainties in $M_{\rm p} < 1/3$ & 599 & 823 \\
Transiting planets & 314 & 364 \\
RV-characterized mass & 306 & 350 \\
$1-4\,R_\oplus$ & 76 & 109 \\
Period $>1$ d & 71 & 100 \\ 
HARPS/HARPS-N/HIRES RV data  & 44 & 65 \\ \hline
\end{tabular}}
\flushleft
{\scriptsize
 $N_{\rm s}$ and $N_{\rm p}$ are the numbers of host stars and planets during the process of sample selection in Section \ref{sec.sample}.}
\end{table}

\begin{figure}[t]
\centering
\includegraphics[width=\linewidth]{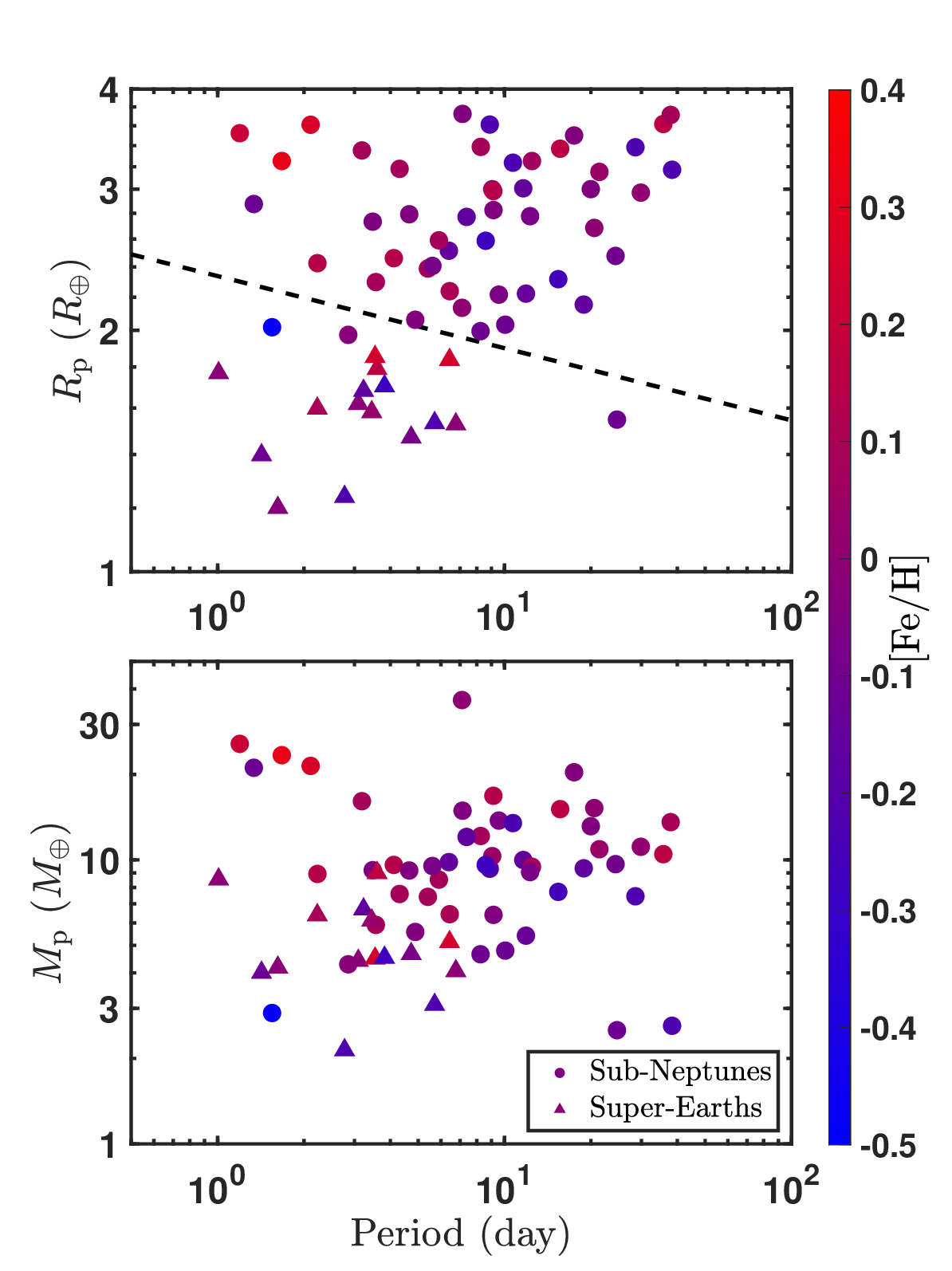}
\caption{The orbital periods vs. planetary radii (Top) and masses (Bottom) coloured by the metallicities of host stars from SWEET-Cat homogenous sample for the selected planets with reliable mass measurements.
Sub-Neptunes and Super-Earths are plotted as solid points and triangles.
The dashed lines denotes the centre of radius valley when stellar mass is equal to $1\, M_\odot$.
\label{figRpMp_P}}
\end{figure}

{After applying these screening criteria, we obtained 65 planets ({50 sub-Neptunes and 15 super-Earths}) with reliable mass measurements derived from relatively homogenous RV datasets.
Table \ref{tab:sampleprocedure} is a rundown of the above sample selection process.}
The stellar and planetary properties of our sample are listed in Table \ref{tab:RV_catalog}.
Figure \ref{figRpMp_P} shows the radius-period (Top) and mass-period (Bottom) diagrams for the selected planets with reliable mass measurements and homogeneous stellar parameter determinations.

Since our subsequent analysis focuses on the relationship between planetary properties and host star metallicity, we further compare the typical RV measurement uncertainties of the host stars in the two samples and the resulted $p-$ values for Kolmogorov–Smirnov test is 0.5369, suggesting no statistically significant difference.
We then compute the Pearson correlation coefficient $R$ between the RV uncertainties and $\rm [Fe/H]$. 
The resulting coefficients $R$ are 0.0769 and 0.0343 with corresponding p-values of 0.5954 and 0.9115 for sub-Neptunes and super-Earths respectively, suggesting no (statistically significant) correlation.
This is also consistent with previous results indicating that $\rm [Fe/H]$ is not the dominant contributor to the uncertainty budget \citep{2001A&A...374..733B}.

\section{Statistical analyses}
\label{sec.results.Observation}

\subsection{ Planet-to-star mass distributions: Sub-Neptunes vs. Super-Earths}
\label{sec.results.massdistribution}

{ As shown in Figure \ref{figRpMp_P}, sub-Neptunes appear to be more massive than super-Earths. 
Previous theoretical studies \citep{2019A&A...632A...7L} and observational \citep{2018ApJ...856L..28P,2019ApJ...874...91W,2021AJ....162...69K} have suggested that isolated/characteristic mass of Kepler-like planets increases linearly with stellar mass as $M_{\rm p} \propto M_*$. 
Therefore, in the subsequent analysis, we use the planet-to-star mass ratio $\frac{M_{\rm p}}{M_*}$ to account for the effect of stellar mass. 

We first compare the $\frac{M_{\rm p}}{M_*}$ distributions of the sub-Neptunes and super-Earths.
As shown in Figure \ref{figMpMsdistribution0}, sub-Neptunes exhibit systematically higher $\frac{M_{\rm p}}{M_*}$ than super-Earths.
We further quantify this difference using the Anderson–Darling (AD) and Kolmogorov–Smirnov (KS) tests. The resulting $p$-values are $1.99 \times 10^{-6}$ and $6.97 \times 10^{-6}$ respectively, suggesting a significant difference between the two populations.

\begin{figure}[!t]
\centering
\includegraphics[width=\linewidth]{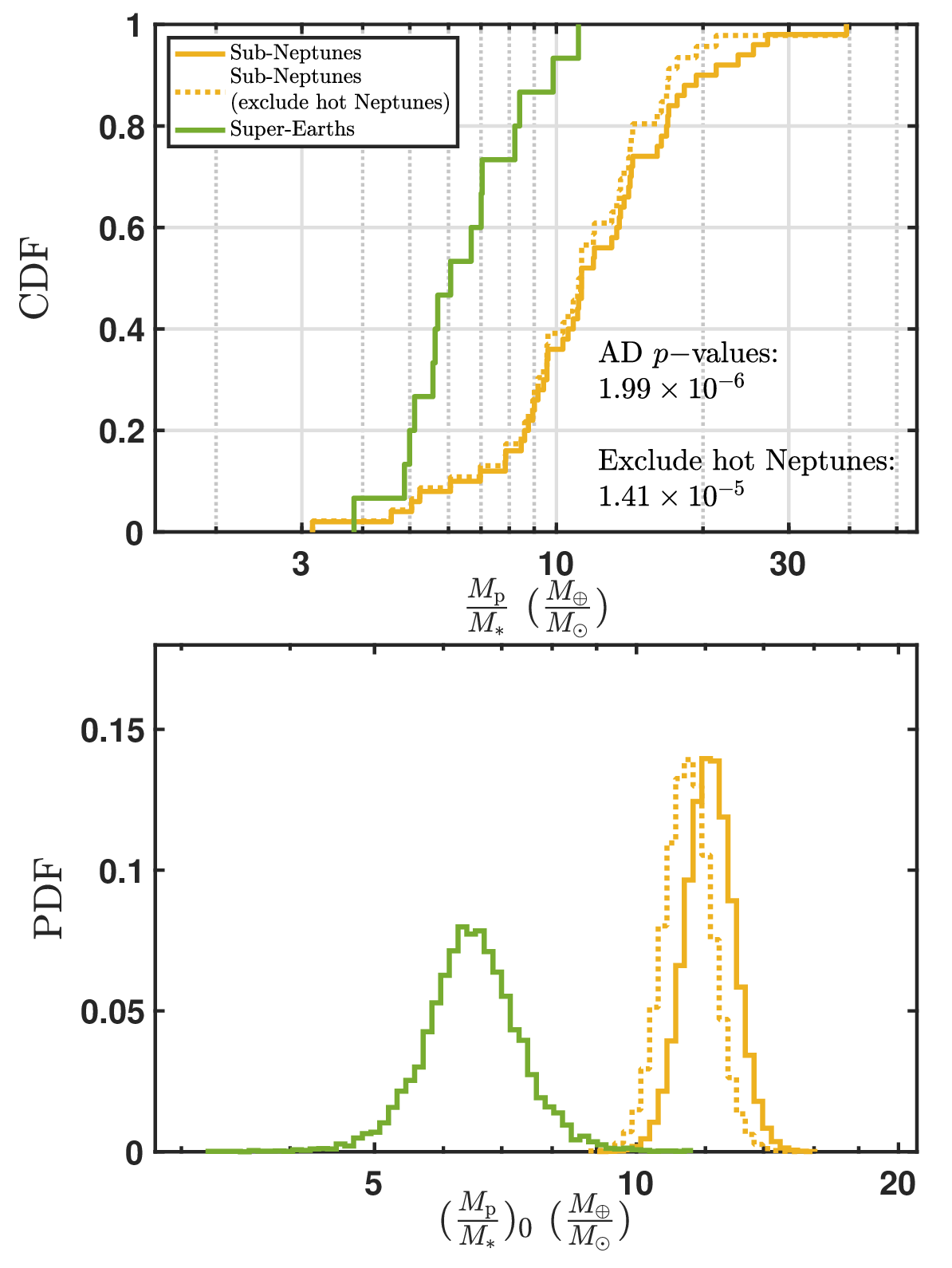}
\caption{ 
Top: The cumulative distributions of the planet-to-star mass ratio $\frac{M_{\rm p}}{M_*}$ for the selected sub-Neptunes (brown) and super-Earths (green) with reliable masses derived from RV measurements.
In the bottom-right corner, we print the $p-$ values of AD test.
Bottom: The probability distributions of 
characteristic median mass ratios $\frac{M_{\rm p}}{M_*}_0$ for the selected sub-Neptunes (brown) and super-Earths (green) after accounting for the dependence on stellar metallicity, and the effects of measurement uncertainties and intrinsic scatter.
The dotted lines represent the results after excluding hot Neptunes.
\label{figMpMsdistribution0}}
\end{figure}

In the subsequent Section \ref{sec.results.obs.massFeH}, we further investigate the dependence of the planet-to-star mass ratio on stellar metallicity. 
The fitted intercepts $\left(\frac{M_{\rm p}}{M_*} \right)_0$ represent the characteristic median mass ratios, after accounting for the influence of stellar metallicity and the effects of measurement uncertainties, intrinsic scatter.
In the bottom panel of Figure \ref{figMpMsdistribution0}, we show the probability distributions of $\left(\frac{M_{\rm p}}{M_*} \right)_0$.
As can be seen, the median mass ratio of sub-Neptunes ($12.1^{+0.8}_{-0.8} \frac{M_\oplus}{M_\odot}$) is higher than that of super-Earths ($6.4^{+0.6}_{-0.5} \frac{M_\oplus}{M_\odot}$), with a confidence level of 99.9992\% ($\sim 4.5 \, \sigma$).
}

\subsection{The mass-metallicity correlation}
\label{sec.results.obs.massFeH}
\begin{figure}[!t]
\centering
\includegraphics[width=\linewidth]{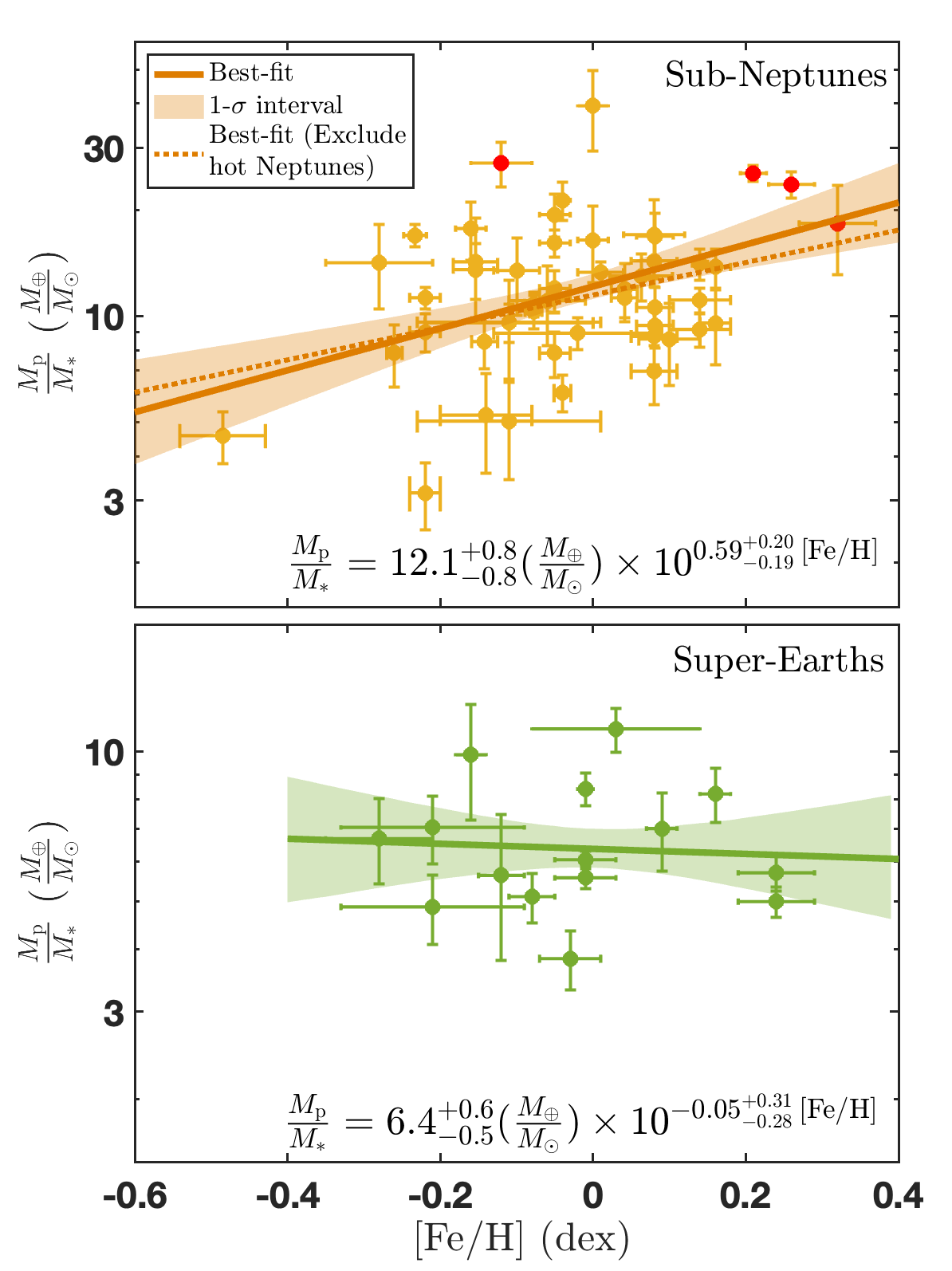}
\caption{ The planet-to-star mass ratio $\frac{M_{\rm p}}{M_*}$ as a function of stellar metallicity $\rm [Fe/H]$ from SWEET-Cat homogenous dataset for the selected sub-Neptunes (Top) and super-Earths (Bottom) with reliable masses derived from RV measurements.
Hot Neptunes are plotted as solid red points.
The solid lines and shaded regions indicate the best-fit relations and their \(1\sigma\) region for the full selected sample. 
The dotted lines show the best-fit relations after excluding the hot Neptunes (solid red points).
\label{figPlanetMpMs_FeH}}
\end{figure}

In this subsection, we further perform a fit to the relationship between host star metallicity and planetary mass.
Figure \ref{figPlanetMpMs_FeH} displays $\frac{M_{\rm p}}{M_*}$ as a function of stellar $\rm [Fe/H]$ for the selected planets.
To further quantify the relationship, we fit the $\frac{M_{\rm p}}{M_*}$ and $\rm [Fe/H]$ with the following functional form:
{
\begin{equation}
   \frac{M_{\rm p}}{M_*} = \left(\frac{M_{\rm p}}{M_*} \right)_0 \times 10^{\beta \, \rm [Fe/H]}
   \label{eqMpMs_FeH}
\end{equation}}
{The fitting procedure is implemented via the LinMix code \citep{2007ApJ...665.1489K}, a standard astronomical tool dedicated to linear regression that robustly handles bidirectional measurement uncertainties on both X and Y variables.
Relying on a hierarchical Bayesian formalism, it explicitly introduces an intrinsic scatter parameter to quantify physical dispersion surrounding the true linear trend, statistically decoupling this intrinsic dispersion from observational uncertainties.
The 1-$\sigma$ intervals of the fitted parameters are set as the 50$\pm$34.1 percentiles in the corresponding distributions.}

The fitting results are as follows:
\begin{enumerate}
    \item Sub-Neptunes. 
    As can be seen in the top panel, their $\frac{M_{\rm p}}{M_*}$ exhibits an increasing trend with stellar $\rm [Fe/H]$.
    {The resulted best-fit is as follows:
    \begin{equation}
      \frac{M_{\rm p}}{M_*} = 12.1^{+0.8}_{-0.8} \left(\frac{M_\oplus}{M_\odot}\right) \times 10^{0.59^{+0.20}_{-0.19} \, \rm [Fe/H]}.
     \end{equation}
     Out of 1,000,000 sets of resampled data, $\beta$ is larger than zero in 998,380 cases, corresponding to a 99.8380\% ($3.1 \, \sigma$) confidence level for a positive $\frac{M_{\rm p}}{M_*}-\rm [Fe/H]$ correlation. }
     
     \item Super-Earths. As shown in the bottom panel, their $\frac{M_{\rm p}}{M_*}$ is broadly unchanged with $\rm [Fe/H]$. 
     {The resulted best-fit is as follows:
    \begin{equation}
      \frac{M_{\rm p}}{M_*} = 6.4^{+0.6}_{-0.5} \left(\frac{M_\oplus}{M_\odot}\right) \times 10^{-0.05^{+0.31}_{-0.28} \, \rm [Fe/H]}.
     \end{equation}
     The fitted $\beta$ is $-0.05^{+0.31}_{-0.28}$, which is consistent with zero within $1\,\sigma$ and suggests that $\frac{M_{\rm p}}{M_*}$ having no significant dependence on $\rm [Fe/H]$ for super-Earths.}
\end{enumerate}

Furthermore, { in 999,992 and 958,070 cases out of 1,000,000 resampling realizations, the fitted $\left(\frac{M_{\rm p}}{M_*} \right)_0$ and $\beta$  for sub-Neptunes are larger than that for super-Earths, corresponding to confidence levels of 99.9992\% ($\sim 4.5\, \sigma$) and 95.8070\% ($\sim 2.0\, \sigma$) respectively.}
This suggests that sub-Neptunes have systematically higher characteristic planet-to-star mass ratios and provides tentative evidence for a difference in the mass–metallicity correlations between the two populations.

As a complementary non-parametric test, we calculated the unweighted Kendall’s \(\tau\) for both populations. For sub-Neptunes, {we obtain \(\tau=0.21\) with a \(p\)-value of 0.034}, indicating a statistically significant positive monotonic association between planetary mass and host-star metallicity. 
For super-Earths, we obtain {\(\tau=0.039\) with a \(p\)-value of 0.842}, providing no statistically significant evidence for a monotonic association. 
These results are broadly consistent with the LinMix analyses.

Among our sample, several planets (i.e., K2-100 b, TOI-132 b, TOI-2196 b, and NGTS-4 b) are identified as hot Neptune planets residing in the Neptune desert/savanna referring to the boundaries defined in \cite{2024A&A...689A.250C}.
{Although TOI-908 b was previously considered to lie just within the Neptune desert boundary \citep{Hawthorn2023b} defined by \cite{2016A&A...589A..75M}, it falls outside the boundary defined by \cite{2024A&A...689A.250C} (see their Equation 6-9 and Figure 4). 
For a planet with a radius of \(3.35\,R_\oplus\), the corresponding orbital-period boundary is approximately 2.0 days.
Since its orbital period is 3.18 days, TOI-908 b is therefore retained in our baseline sub-Neptune sample.}
Recent studies have suggested that this population preferentially occurs around metal-rich host stars \citep{2018AJ....155...89P,2018PNAS..115..266D,2025AJ....169..117V,2025MNRAS.539.3138D}. 
This raises the question of whether the difference in mass distributions and positive mass–metallicity correlation shown in Figure \ref{figMpMsdistribution0} and \ref{figPlanetMpMs_FeH} could be driven by a small number of short-period sub-Neptunes. 
{ To quantitatively assess their impact, we excluded these hot Neptunes and compare the cumulative distribution of $\left(\frac{M_{\rm p}}{M_*} \right)$ of the left sub-Neptunes with that of super-Earths.
The resulted $p-$values of AD and KS tests are $1.41 \times 10^{-5}$ and $1.69 \times 10^{-5}$, respectively.
Out of the 1,000,000 sets of resampled data, the fitted $\left(\frac{M_{\rm p}}{M_*}\right)_0$ of sub-Neptunes is larger than super-Earths for 999,970 times, corresponding to a confidence level of $\sim 4.2 \, \sigma$.}

We then refitted the correlation between the planetary-to-stellar mass ratio and host-star metallicity for the sub-Neptune sample using the linmix code. 
The best-fit is as follows:
\begin{equation}
      \frac{M_{\rm p}}{M_*} = 11.5^{+0.8}_{-0.8} \left(\frac{M_\oplus}{M_\odot}\right) \times 10^{0.46^{+0.21}_{-0.19} \, \rm [Fe/H]}.
     \end{equation}
The fitted $\beta$ decreases from $0.59^{+0.20}_{-0.19}$ to $0.46^{+0.21}_{-0.19}$, with the corresponding confidence level decreasing from { 99.8380\% ($\sim 3.1$ $\sigma$) to 98.4218\% ($\sim 2.4$ $\sigma$).}
This suggests that hot sub-Neptunes do contribute to the observed mass–metallicity correlation among sub-Neptunes. However, the positive correlation remains evident even after excluding them, indicating that the trend is not solely driven by short-period sub-Neptunes.

{\subsection{Robustness Tests Excluding Potentially
Problematic Planets}
\label{sec.Robusttest}

To assess the robustness of our results against potential uncertainties in individual systems, we perform additional tests by excluding potentially problematic planets, which is as follows:
\begin{enumerate}
    \item {Planets in Young systems. 
    HD 63433 and K2-100 are young stars and stellar activity could make precise RV mass measurements challenging, potentially affecting the reliability of the inferred planetary masses.}
    In particular, the planetary mass of HD 63433 b listed in the NASA Exoplanet Archive (NEA), \(37.3 \pm 9.6\,M_\oplus\), is adopted from \cite{Polanski2024}. However, \cite{Mallorqu2023} reported a \(3\sigma\) upper limit of \(M_p < 21.76\,M_\oplus\). This substantial discrepancy warrants caution when adopting the planetary mass in our statistical analysis. 
    Moreover, given its large planet-to-star mass ratio, HD 63433 b may exert substantial leverage on the fitted correlation.

    \item {Planets with anomalous rescaled parameters.
    As mentioned before in Section \ref{sec.sample}, some planets when rescaling the planetary parameters to the SWEET-Cat scale could lead to changes in planet classification or yield physically implausible values. }

    \item HD 219134 b, c. HD 219134 does not meet the binary-star exclusion criterion adopted in Section \ref{sec.sample}. 
    However, a possible wide-separation stellar companion has been reported in the literature, although its physical association with HD 219134 has not been firmly established \citep{2008MNRAS.389..869E}.
\end{enumerate}
These exclusions are applied only in the robustness tests and do not alter the baseline sample defined by the selection criteria in Section 2.

\begin{figure}[!t]
\centering
\includegraphics[width=\linewidth]{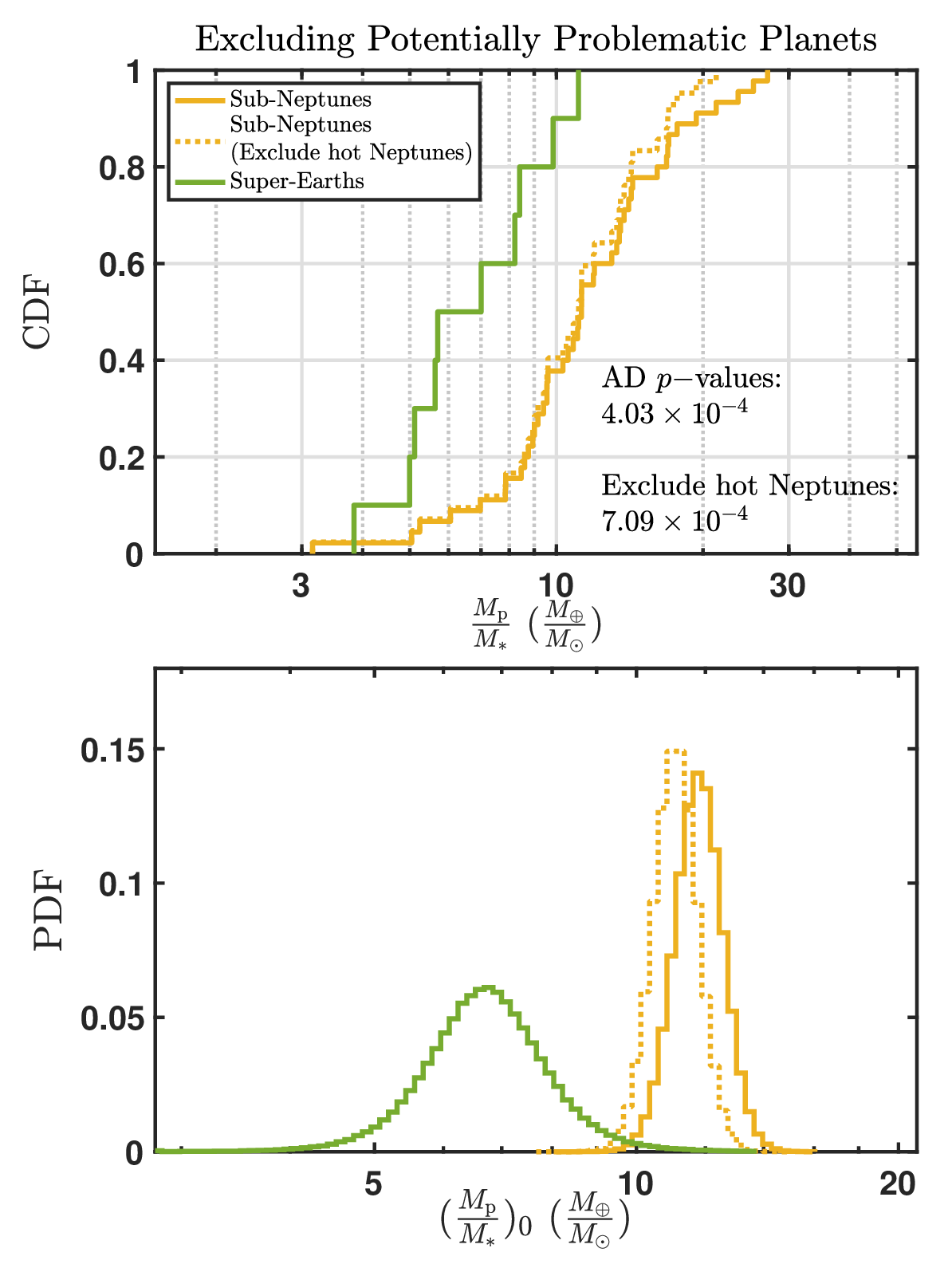}
\caption{ Similar to Figure \ref{figMpMsdistribution0} but after excluding potentially
problematic planets.
\label{figMpMsdistribution1}}
\end{figure}

After excluding the above-mentioned planets, we repeat the fitting analysis to assess the robustness of our results.
The remaining sample contains 45 sub-Neptunes and 10 super-Earths.
{ Figure \ref{figMpMsdistribution1} displays the cumulative distributions of the planet-to-star mass ratio.
The $p$-values from the two-sample AD and KS tests are $4.03 \times 10^{-4}$ and $1.14 \times 10^{-3}$, respectively, indicating a statistically significant difference between the two distributions. 
Furthermore, the fitted $\left(\frac{M_{\rm p}}{M_*} \right)_0$ for the remaining sub-Neptune sample is larger than that for super-Earths, with a confidence level of 99.8086\% ($\sim 3.1 \, \sigma$).}
Figure \ref{figPlanetMpMs_FeH1} shows the best-fits of mass-metallicity correlations after removing these planets.
For sub-Neptunes, the fitted slope $\beta = 0.49^{+0.22}_{-0.21}$, corresponding to a confidence level of a positive correlation of 98.6270\% ($\sim 2.5 \,\sigma$). 
The fitting slope $\beta$ for super-Earths is $-0.14^{+0.49}_{-0.51}$, suggesting no significant correlation. 
Although the statistical significance decreases slightly, the main conclusions persists, suggesting that the result is not driven by these potentially problematic planets. 

\begin{figure}[!t]
\centering
\includegraphics[width=\linewidth]{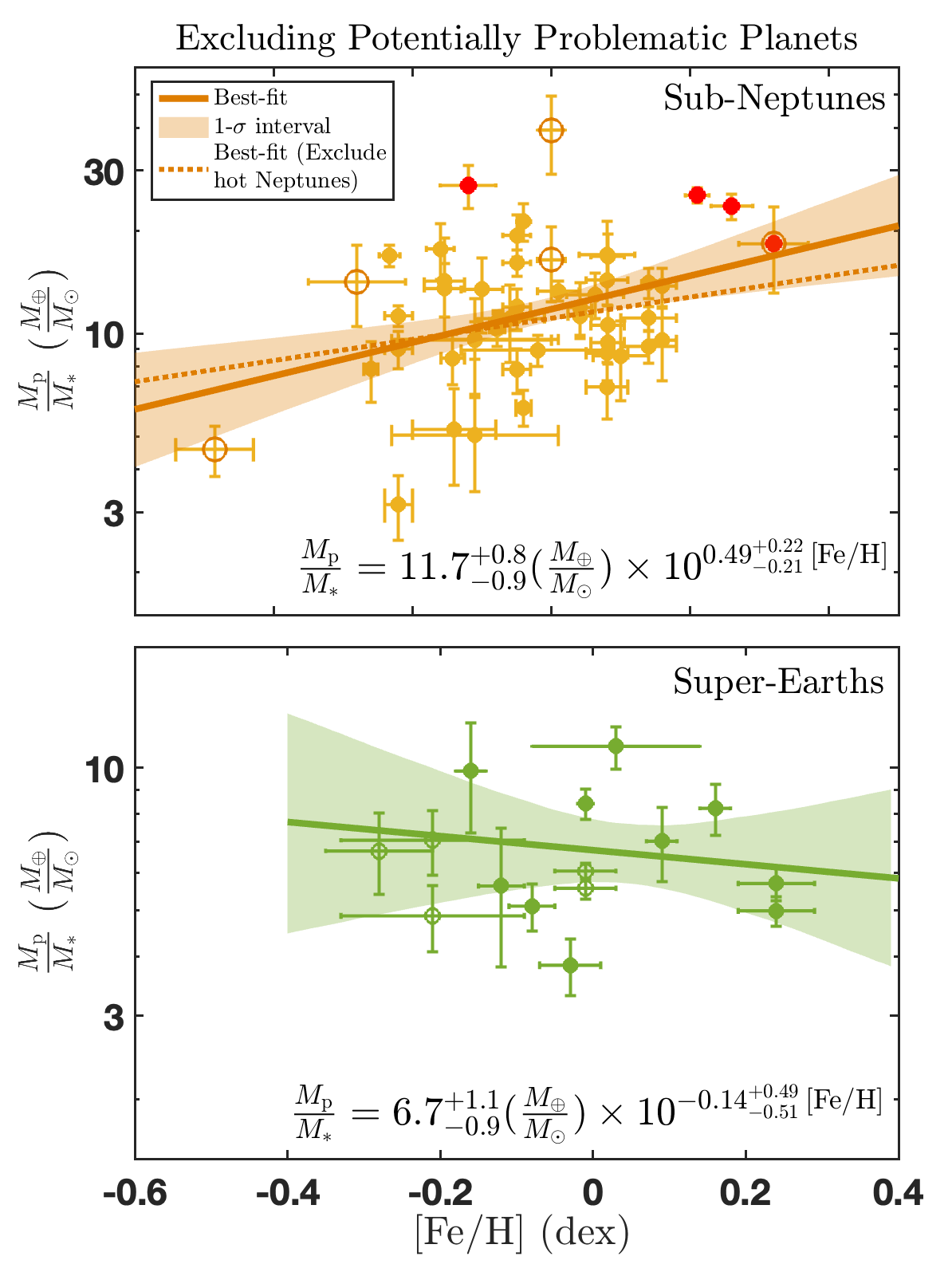}
\caption{ Similar to Figure \ref{figPlanetMpMs_FeH} but excluding the potentially problematic planets (open circles).
Hot Neptunes are plotted as solid red points. 
Note that K2-100 b belongs to both categories and is therefore represented by a solid red point with an open-circle overlay.
The solid lines and shaded regions indicate the best-fit relations and their \(1\sigma\) region for the selected sample after removing the potentially problematic planets (open circles). 
The dotted lines show the best-fit relations after excluding both the potentially problematic planets (open circles) and hot Neptunes (solid red points).
\label{figPlanetMpMs_FeH1}}
\end{figure}

{ We further exclude both potentially problematic planets and hot Neptunes to examine whether the mass difference and mass–metallicity relation between sub-Neptunes at relatively longer orbital periods and super-Earths remain robust.
As shown by the dotted lines in Figure \ref{figMpMsdistribution1}, the remaining sub-Neptunes still exhibit systematically higher masses than super-Earths. 
The $p$-values from the two-sample AD and KS tests are $7.09\times10^{-4}$ and $1.46\times10^{-3}$ respectively, further supporting a significant difference between their cumulative mass distributions. Moreover, the fitted $\left(\frac{M_{\rm p}}{M_*} \right)_0$ for the remaining sub-Neptune sample is larger than that for super-Earths, with a confidence level of 99.6774\% ($\sim 3.0 \, \sigma$).
Regarding the mass–metallicity relation, as shown in Figure \ref{figPlanetMpMs_FeH1}, the fitted slope $\beta$ decreases to $0.31^{+0.21}_{-0.19}$, with a significance of 90.8805\% ($\sim 1.7 \, \sigma$).
Since these potentially problematic planets are not confirmed to have unreliable measurements, their exclusion represents a conservative choice. 
Moreover, it is not yet clear whether hot Neptunes constitute a physically distinct population from other sub-Neptunes.
The resulting significances should thus be regarded as a conservative estimate.
}

\section{Discussion and summary}
\label{sec.dis.sum}

Based on a carefully selected sample of planets with reliable mass measurements from the NASA exoplanet archive and homogenous stellar parameters from SWEET-Cat dataset (Section \ref{sec.sample}, Figure \ref{figRpMp_P}, Table \ref{tab:RV_catalog}), { we investigate whether planetary mass distribution differs for planets above and below the radius valley, i.e., sub-Neptunes and super-Earths and how their masses depend on stellar metallicity.
We find that after eliminating the influence of stellar mass and metallicity, sub-Neptunes have systematically higher characteristic planet-to-star mass ratios than super-Earths by a factor of $\sim 2$, at a significance of 99.9992\% ($\sim 4.5 \, \sigma$, Section \ref{sec.results.massdistribution}, Figure \ref{figMpMsdistribution0}).
We also find that, the planet-to-star mass ratio of sub-Neptunes are positively correlated with stellar $\rm [Fe/H]$, with a confidence level of 99.8380\% ($\sim 3.1 \, \sigma$, Section \ref{sec.results.obs.massFeH}, Figure \ref{figPlanetMpMs_FeH}).
In contrast, the masses of super-Earths show no significant correlation with stellar metallicity.
Our analysis also provides tentative evidence ($\sim 2\, \sigma$) that the mass–metallicity correlation may be stronger for sub-Neptunes than for super-Earths.
We further examined the influence of hot Neptunes {(Section \ref{sec.results.obs.massFeH})} and potentially problematic planets in our sample (Section \ref{sec.Robusttest}).
The statistical significance of the differences in the mass distributions decreases to $\sim 4.2\, \sigma$, $\sim 3.1\, \sigma$ and $\sim 3.0\, \sigma$ after excluding hot Neptunes, potentially problematic planets, and both categories simultaneously respectively, indicating that the differences remain robust against these exclusions (Figure \ref{figMpMsdistribution1}).
However, the positive mass–metallicity correlation becomes more tentative, with statistical significances decrease to $\sim 1.7-2.5\, \sigma$ across these tests (Figure \ref{figPlanetMpMs_FeH1}). 
The weakening of the positive mass–metallicity correlation after excluding hot Neptunes may be consistent with the picture proposed by \cite{2016MNRAS.461.1841C}, in which the upper envelope of Neptune masses increases with stellar metallicity.
These results highlight the need for larger samples and future observations to further test and refine the inferred mass–metallicity correlation.}

The above results are consistent with a growing body of observational evidence on planet-stellar metallicity correlations.
Hot sub-Neptune host stars are reported to have an enhanced
mean metallicity \citep{2018AJ....155...89P} and planets larger than the rocky regime are more commonly found around metal-rich hosts \citep{2014Natur.509..593B,2018MNRAS.480.2206O,2022AJ....163..249C}. 
The radii of Sub-Neptunes are also found to be positively-correlated with the stellar $\rm [Fe/H]$ \citep{2022AJ....163..249C}.
The upper mass boundary of Neptune-size planets ($10-40 M_\oplus$) was found to increase with stellar metallicity \citep{2016MNRAS.461.1841C}, whereas no significant correlation was found for super-Earths ($<10 M_\oplus$).
Recently, \cite{2026ApJ..1002L..42C} reported that sub-Neptunes show a stronger correlation with cold Jupiters than super-Earths in metal-rich systems.

Our results extend and connect previous studies, providing new constraints on the formation of sub-Neptunes. 
{ Our finding that sub-Neptunes have a generally higher characteristic mass than super-Earths suggests that atmospheric loss alone may not fully account for the observed distinction between the two populations. Alternatively, intrinsically different mass distributions may arise from distinct formation pathways. For example, models involving orbital migration suggest that sub-Neptunes preferentially form at larger orbital distances and thus have larger masses \citep[e.g.,][]{2024NatAs...8..463B}. 
Another possibility was recently proposed by \cite{2026NatAs.tmp..239M}, who suggested that planets experiencing substantial giant impacts may grow more massive and retain their primordial atmospheres, thereby becoming sub-Neptunes.
The systematically higher characteristic mass of sub-Neptunes found in our analysis is consistent with these scenarios involving migrations and/or giant impacts.}
Furthermore, within the core-accretion framework, metal-rich disks contain larger solid reservoirs and can sustain higher pebble fluxes, enabling planetary cores to grow more rapidly and reach the masses required for efficient migration and runaway gas accretion at earlier times \citep{2012A&A...547A.111M,2021A&A...656A..69E,2023EPJP..138..181E,2023ApJ...952L..20C,2025A&A...701A..94C}.
Together with previous results, our results suggest that a fraction of massive sub-Neptunes represent stalled giant-planet cores whose gas accretion was interrupted before reaching Jovian masses. Several mechanisms could plausibly halt runaway growth, including (1) competition with already formed giant planets that deplete the local gas reservoir \citep[e.g.,][]{2014A&A...572A..35L,2015A&A...582A..99I,2019A&A...627A..83L} or disrupt the inner systems \citep{2021A&A...656A..71S}, consistent with the previously reported enhanced correlations between sub-Neptunes and cold Jupiters in metal-rich systems \citep{2026ApJ..1002L..42C}; 
(2) migration into disk regions with less favourable conditions for sustained gas accretion \citep{2012A&A...547A.111M,2021A&A...656A..69E};
(3) partial gap opening in the protoplanetary disk, which can regulate and limit further gas inflow \citep{2019ApJ...878...36L}.
Such a scenario provides a natural explanation for both the positive correlations between sub-Neptune masses and stellar metallicity found in this work, and previously reported metallicity dependence. }

{It is worth noting that our sample remains relatively small and contains only a very small number of stars with metallicity $\rm [Fe/H] \lesssim -0.2$ dex. 
Future RV surveys and transit-timing studies will continue to expand the planetary sample with precise mass measurements, especially on the low-metallicity regime. 
Such expanded samples will test our results, and provide more insights into the formation and evolution of sub-Neptunes and super-Earths.}

\begin{acknowledgments}
This work is supported by the National Natural Science 
Foundation of China (Grant No. 12403071, 12650004), the National Key R\&D Program 
of China (Grant No. 2024YFA1611803), and the science research grants from the China Manned Space Project (CMS-CSST-2025-A16, CMS-CSST-2021-B09, CMS-CSST-2021-B12, and CMS-CSST-2021-A10).
\end{acknowledgments}

\startlongtable
\begin{deluxetable*}{lccccccccc}
\tablecaption{Catalog of selected RV sample} \label{tab:RV_catalog}
\tabletypesize{\scriptsize}
\tablewidth{0pt}
\tablehead{
\colhead{Planet name} &
\colhead{$T_{\rm eff}$ [K]} & \colhead{$M_*$ [$M_\odot$]} & \colhead{$R_*$ [$R_\odot$]} & \colhead{$\rm [Fe/H]$} & \colhead{$M_{\rm p}$ [$M_\oplus$]} & \colhead{$R_{\rm p}$ [$R_\oplus$]} & \colhead{$\rm Period$ [day]} & 
\colhead{Type} & 
\colhead{Reference}  
} 
\startdata
EPIC 249893012 b & $5567 \pm 21$ & $1.10 \pm 0.01$ & $1.57 \pm 0.05$ & $0.16 \pm 0.02$ & $9.00^{+1.12}_{-1.11}$ & $1.79^{+0.08}_{-0.07}$ & 3.60 & Super-Earth & 1 \\
EPIC 249893012 c & $5567 \pm 21$ & $1.10 \pm 0.01$ & $1.57 \pm 0.05$ & $0.16 \pm 0.02$ & $15.09^{+1.89}_{-1.94}$ & $3.37^{+0.16}_{-0.13}$ & 15.62 & Sub-Neptune & 1 \\
EPIC 249893012 d & $5567 \pm 21$ & $1.10 \pm 0.01$ & $1.57 \pm 0.05$ & $0.16 \pm 0.02$ & $10.47^{+2.53}_{-2.49}$ & $3.62^{+0.12}_{-0.11}$ & 35.75 & Sub-Neptune & 1
\\
GJ 3090 b & $3701 \pm 91$ & $0.48 \pm 0.02$ & $0.47 \pm 0.02$ & $-0.02 \pm 0.11$ & $4.29^{+0.45}_{-0.45}$ & $1.97^{+0.05}_{-0.05}$ & 2.85 & Sub-Neptune & 2  \\
HD 106315 b & $6591 \pm 87$ & $1.24 \pm 0.03$ & $1.18 \pm 0.04$ & $-0.06 \pm 0.05$ & $13.75^{+3.49}_{-3.49}$ & $2.22^{+0.15}_{-0.15}$ & 9.55 & Sub-Neptune & 3 \\
HD 137496 b & $5799 \pm 61$ & $1.09 \pm 0.01$ & $1.46 \pm 0.05$ & $-0.03 \pm 0.04$ & $4.18^{+0.57}_{-0.57}$ & $1.20^{+0.06}_{-0.05}$ & 1.62 & Super-Earth & 4 \\
HD 152843 b & $6304 \pm 25$ & $1.18 \pm 0.01$ & $1.41 \pm 0.05$ & $-0.14 \pm 0.02$ & $9.99^{+1.74}_{-1.64}$ & $3.01^{+0.11}_{-0.11}$ & 11.62 & Sub-Neptune & 5 \\
HD 183579 b & $5779 \pm 13$ & $0.96 \pm 0.003$ & $1.00 \pm 0.03$ & $-0.04 \pm 0.01$ & $20.35^{+2.59}_{-2.49}$ & $3.50^{+0.07}_{-0.06}$ & 17.47 & Sub-Neptune & 6 \\
HD 191939 b & $5365 \pm 25$ & $0.83 \pm 0.005$ & $1.00 \pm 0.03$ & $-0.22 \pm 0.02$ & $9.31^{+0.65}_{-0.65}$ & $3.61^{+0.08}_{-0.08}$ & 8.88 & Sub-Neptune & 7 \\
HD 191939 c & $5365 \pm 25$ & $0.83 \pm 0.005$ & $1.00 \pm 0.03$ & $-0.22 \pm 0.02$ & $7.45^{+0.93}_{-0.93}$ & $3.38^{+0.08}_{-0.08}$ & 28.58 & Sub-Neptune & 7 \\
HD 191939 d & $5365 \pm 25$ & $0.83 \pm 0.005$ & $1.00 \pm 0.03$ & $-0.22 \pm 0.02$ & $2.61^{+0.56}_{-0.56}$ & $3.17^{+0.07}_{-0.07}$ & 38.35 & Sub-Neptune & 7 \\
HD 207496 b & $4819 \pm 94$ & $0.75 \pm 0.01$ & $0.77 \pm 0.03$ & $0.10 \pm 0.04$ & $6.44^{+1.69}_{-1.69}$ & $2.24^{+0.12}_{-0.10}$ & 6.44 & Sub-Neptune & 8 \\
HD 213885 b & $5878 \pm 18$ & $1.02 \pm 0.004$ & $1.12 \pm 0.04$ & $-0.01 \pm 0.01$ & $8.54^{+0.64}_{-0.63}$ & $1.77^{+0.05}_{-0.05}$ & 1.01 & Super-Earth & 9 \\
HD 219134 b & $4775 \pm 99$ & $0.73 \pm 0.01$ & $0.79 \pm 0.03$ & $-0.01 \pm 0.04$ & $4.42^{+0.18}_{-0.18}$ & $1.62^{+0.06}_{-0.06}$ & 3.09 & Super-Earth & 10 \\
HD 219134 c & $4775 \pm 99$ & $0.73 \pm 0.01$ & $0.79 \pm 0.03$ & $-0.01 \pm 0.04$ & $4.06^{+0.21}_{-0.21}$ & $1.53^{+0.05}_{-0.05}$ & 6.76 & Super-Earth & 10 \\
HD 260655 b$^*$ & $3803 \pm 10$ & $0.44 \pm 0.01$ & $0.44 \pm 0.003$ & $-0.21 \pm 0.12$ & $2.14^{+0.34}_{-0.34}$ & $1.24^{+0.02}_{-0.02}$ & 2.77 & Super-Earth & 11 \\
HD 260655 c$^*$ & $3803 \pm 10$ & $0.44 \pm 0.01$ & $0.44 \pm 0.003$ & $-0.21 \pm 0.12$ & $3.09^{+0.48}_{-0.48}$ & $1.53^{+0.05}_{-0.05}$ & 5.71 & Super-Earth & 11 \\
HD 3167 c & $5286 \pm 37$ & $0.84 \pm 0.01$ & $0.87 \pm 0.03$ & $0.01 \pm 0.03$ & $11.12^{+0.78}_{-0.74}$ & $2.97^{+0.45}_{-0.21}$ & 29.85 & Sub-Neptune & 12 \\
HD 63433 b & $5671 \pm 26$ & $0.93 \pm 0.01$ & $0.93 \pm 0.03$ & $0.00 \pm 0.02$ & $36.54^{+9.40}_{-9.40}$ & $2.13^{+0.09}_{-0.07}$ & 7.11 & Sub-Neptune & 13 \\
HD 63433 c & $5671 \pm 26$ & $0.93 \pm 0.01$ & $0.93 \pm 0.03$ & $0.00 \pm 0.02$ & $15.22^{+3.78}_{-3.72}$ & $2.68^{+0.11}_{-0.09}$ & 20.54 & Sub-Neptune & 13 \\
HD 63935 b & $5542 \pm 22$ & $0.92 \pm 0.01$ & $0.99 \pm 0.03$ & $0.04 \pm 0.02$ & $10.31^{+1.57}_{-1.47}$ & $3.00^{+0.10}_{-0.08}$ & 9.06 & Sub-Neptune & 14 \\
HD 63935 c & $5542 \pm 22$ & $0.92 \pm 0.01$ & $0.99 \pm 0.03$ & $0.04 \pm 0.02$ & $10.90^{+1.96}_{-1.87}$ & $3.15^{+0.09}_{-0.08}$ & 21.40 & Sub-Neptune & 14 \\
HD 73583 b & $4661 \pm 76$ & $0.69 \pm 0.01$ & $0.59 \pm 0.02$ & $-0.15 \pm 0.03$ & $9.82^{+3.27}_{-2.98}$ & $2.51^{+0.09}_{-0.09}$ & 6.40 & Sub-Neptune & 15 \\
HD 73583 c & $4661 \pm 76$ & $0.69 \pm 0.01$ & $0.59 \pm 0.02$ & $-0.15 \pm 0.03$ & $9.34^{+1.73}_{-1.64}$ & $2.15^{+0.09}_{-0.08}$ & 18.88 & Sub-Neptune & 15 \\
HIP 29442 c & $5289 \pm 69$ & $0.90 \pm 0.02$ & $1.17 \pm 0.04$ & $0.24 \pm 0.05$ & $4.50^{+0.32}_{-0.32}$ & $1.85^{+0.05}_{-0.05}$ & 3.54 & Super-Earth & 16 \\
HIP 29442 d & $5289 \pm 69$ & $0.90 \pm 0.02$ & $1.17 \pm 0.04$ & $0.24 \pm 0.05$ & $5.14^{+0.41}_{-0.41}$ & $1.84^{+0.06}_{-0.06}$ & 6.43 & Super-Earth & 16 \\
K2-3 b & $3788 \pm 96$ & $0.50 \pm 0.02$ & $0.53 \pm 0.02$ & $-0.11 \pm 0.12$ & $4.79^{+0.61}_{-0.60}$ & $2.03^{+0.07}_{-0.07}$ & 10.05 & Sub-Neptune & 17 \\
K2-3 c & $3788 \pm 96$ & $0.50 \pm 0.02$ & $0.53 \pm 0.02$ & $-0.11 \pm 0.12$ & $2.51^{+0.80}_{-0.80}$ & $1.55^{+0.06}_{-0.05}$ & 24.65 & Sub-Neptune & 17 \\
K2-36 b & $4784 \pm 63$ & $0.71 \pm 0.01$ & $0.70 \pm 0.02$ & $-0.12 \pm 0.03$ & $4.01^{+1.31}_{-1.31}$ & $1.40^{+0.08}_{-0.08}$ & 1.42 & Super-Earth & 12 \\
K2-100 b & $6377 \pm 65$ & $1.28 \pm 0.03$ & $1.04 \pm 0.03$ & $0.32 \pm 0.05$ & $23.37^{+6.65}_{-6.65}$ & $3.25^{+0.13}_{-0.13}$ & 1.67 & Sub-Neptune & 18 \\
K2-138 c & $5313 \pm 36$ & $0.85 \pm 0.01$ & $0.86 \pm 0.03$ & $0.08 \pm 0.03$ & $5.90^{+1.06}_{-1.15}$ & $2.30^{+0.12}_{-0.09}$ & 3.56 & Sub-Neptune & 19 \\
K2-138 d & $5313 \pm 36$ & $0.85 \pm 0.01$ & $0.86 \pm 0.03$ & $0.08 \pm 0.03$ & $7.41^{+1.30}_{-1.26}$ & $2.39^{+0.10}_{-0.08}$ & 5.40 & Sub-Neptune & 19 \\
K2-138 e& $5313 \pm 36$ & $0.85 \pm 0.01$ & $0.86 \pm 0.03$ & $0.08 \pm 0.03$ & $12.14^{+1.85}_{-1.86}$ & $3.39^{+0.16}_{-0.11}$ & 8.26 & Sub-Neptune & 19 \\
K2-199 b & $4578 \pm 83$ & $0.68 \pm 0.01$ & $0.66 \pm 0.02$ & $-0.16 \pm 0.02$ & $6.70^{+1.75}_{-1.75}$ & $1.68^{+0.05}_{-0.04}$ & 3.23 & Super-Earth & 20 \\
K2-199 c & $4578 \pm 83$ & $0.68 \pm 0.01$ & $0.66 \pm 0.02$ & $-0.16 \pm 0.02$ & $12.04^{+2.23}_{-2.23}$ & $2.77^{+0.10}_{-0.09}$ & 7.37 & Sub-Neptune & 20 \\
K2-222 b & $6000 \pm 18$ & $0.98 \pm 0.004$ & $1.09 \pm 0.04$ & $-0.26 \pm 0.01$ & $7.72^{+1.54}_{-1.54}$ & $2.32^{+0.10}_{-0.10}$ & 15.39 & Sub-Neptune & 21 \\
K2-233 d & $4802 \pm 59$ & $0.72 \pm 0.01$ & $0.74 \pm 0.02$ & $-0.10 \pm 0.03$ & $9.66^{+2.25}_{-2.44}$ & $2.48^{+0.06}_{-0.06}$ & 24.37 & Sub-Neptune & 22 \\
K2-285 b & $5047 \pm 36$ & $0.77 \pm 0.01$ & $0.83 \pm 0.03$ & $-0.05 \pm 0.02$ & $9.20^{+1.15}_{-1.30}$ & $2.73^{+0.06}_{-0.06}$ & 3.47 & Sub-Neptune & 23 \\
K2-285 c & $5047 \pm 36$ & $0.77 \pm 0.01$ & $0.83 \pm 0.03$ & $-0.05 \pm 0.02$ & $14.90^{+2.17}_{-2.02}$ & $3.72^{+0.08}_{-0.08}$ & 7.14 & Sub-Neptune & 23 \\
K2-291 b & $5541 \pm 24$ & $0.91 \pm 0.01$ & $0.90 \pm 0.03$ & $0.09 \pm 0.02$ & $6.39^{+1.14}_{-1.14}$ & $1.60^{+0.10}_{-0.07}$ & 2.23 & Super-Earth & 24 \\
Kepler-93 b & $5681 \pm 34$ & $0.91 \pm 0.01$ & $0.91 \pm 0.03$ & $-0.08 \pm 0.03$ & $4.67^{+0.53}_{-0.53}$ & $1.47^{+0.02}_{-0.02}$ & 4.73 & Super-Earth & 12 \\
Kepler-1655 b & $6112 \pm 78$ & $1.03 \pm 0.02$ & $1.03 \pm 0.03$ & $-0.14 \pm 0.06$ & $5.41^{+1.70}_{-1.70}$ & $2.22^{+0.08}_{-0.08}$ & 11.87 & Sub-Neptune & 12 \\
NGTS-4 b & $5122 \pm 73$ & $0.78 \pm 0.01$ & $0.76 \pm 0.02$ & $-0.12 \pm 0.04$ & $21.10^{+3.07}_{-3.07}$ & $2.88^{+0.24}_{-0.24}$ & 1.34 & Sub-Neptune & 25 \\
TOI-125 b & $5259 \pm 31$ & $0.82 \pm 0.01$ & $0.87 \pm 0.03$ & $-0.05 \pm 0.02$ & $9.18^{+0.85}_{-0.85}$ & $2.79^{+0.08}_{-0.08}$ & 4.65 & Sub-Neptune & 26 \\
TOI-125 c & $5259 \pm 31$ & $0.82 \pm 0.01$ & $0.87 \pm 0.03$ & $-0.05 \pm 0.02$ & $6.40^{+0.96}_{-0.96}$ & $2.83^{+0.10}_{-0.10}$ & 9.15 & Sub-Neptune & 26 \\
TOI-125 d & $5259 \pm 31$ & $0.82 \pm 0.01$ & $0.87 \pm 0.03$ & $-0.05 \pm 0.02$ & $13.14^{+1.16}_{-1.16}$ & $3.00^{+0.17}_{-0.17}$ & 19.98 & Sub-Neptune & 26 \\
TOI-132 b & $5368 \pm 45$ & $0.91 \pm 0.01$ & $0.95 \pm 0.03$ & $0.26 \pm 0.03$ & $21.42^{+1.82}_{-1.84}$ & $3.61^{+0.14}_{-0.15}$ & 2.11 & Sub-Neptune & 27 \\
TOI-220 b & $5276 \pm 22$ & $0.80 \pm 0.004$ & $0.92 \pm 0.03$ & $-0.23 \pm 0.01$ & $13.47^{+0.98}_{-0.98}$ & $3.24^{+0.16}_{-0.16}$ & 10.70 & Sub-Neptune & 28 \\
TOI-431 d & $4730 \pm 83$ & $0.73 \pm 0.01$ & $0.72 \pm 0.02$ & $0.06 \pm 0.04$ & $9.46^{+1.46}_{-1.42}$ & $3.25^{+0.09}_{-0.09}$ & 12.46 & Sub-Neptune & 29 \\
TOI-544 b $^*$ & $4740 \pm 141$ & $0.62 \pm 0.01$ & $0.63 \pm 0.02$ & $-0.49 \pm 0.06$ & $2.89^{+0.48}_{-0.48}$ & $2.02^{+0.08}_{-0.08}$ & 1.55 & Sub-Neptune & 30 \\
TOI-733 b & $5648 \pm 14$ & $0.92 \pm 0.003$ & $0.98 \pm 0.03$ & $-0.04 \pm 0.01$ & $5.57^{+0.68}_{-0.66}$ & $2.06^{+0.09}_{-0.09}$ & 4.88 & Sub-Neptune & 31 \\
TOI-763 b & $5539 \pm 14$ & $0.88 \pm 0.003$ & $0.95 \pm 0.03$ & $-0.08 \pm 0.01$ & $9.51^{+0.76}_{-0.76}$ & $2.41^{+0.12}_{-0.12}$ & 5.61 & Sub-Neptune & 32 \\
TOI-763 c & $5539 \pm 14$ & $0.88 \pm 0.003$ & $0.95 \pm 0.03$ & $-0.08 \pm 0.01$ & $9.06^{+0.99}_{-0.99}$ & $2.78^{+0.13}_{-0.13}$ & 12.27 & Sub-Neptune & 32 \\
TOI-776 b & $3765 \pm 90$ & $0.49 \pm 0.02$ & $0.61 \pm 0.02$ & $-0.11 \pm 0.11$ & $4.65^{+1.49}_{-1.49}$ & $2.00^{+0.09}_{-0.09}$ & 8.25 & Sub-Neptune & 33 \\
TOI-836 b$^*$ & $4552 \pm 154$ & $0.68^{+0.05}_{-0.04}$ & $0.67 \pm 0.01$ & $-0.28 \pm 0.07$ & $4.53^{+0.92}_{-0.86}$ & $1.70^{+0.07}_{-0.07}$ & 3.82 & Super-Earth & 34 \\
TOI-836.01$^*$ & $4552 \pm 154$ & $0.68^{+0.05}_{-0.04}$ & $0.67 \pm 0.01$ & $-0.28 \pm 0.07$ & $9.60^{+2.70}_{-2.50}$ & $2.59^{+0.09}_{-0.09}$ & 8.60 & Sub-Neptune & 34 \\
TOI-908 b & $5626 \pm 61$ & $0.95 \pm 0.01$ & $1.08 \pm 0.04$ & $0.08 \pm 0.04$ & $16.09^{+4.10}_{-4.03}$ & $3.35^{+0.16}_{-0.16}$ & 3.18 & Sub-Neptune & 35 \\
TOI-1052 b & $6146 \pm 62$ & $1.20 \pm 0.01$ & $1.31 \pm 0.04$ & $0.14 \pm 0.01$ & $16.82^{+1.69}_{-1.69}$ & $2.98^{+0.30}_{-0.25}$ & 9.14 & Sub-Neptune & 36 \\
TOI-1062 b & $5328 \pm 56$ & $0.86 \pm 0.01$ & $0.91 \pm 0.03$ & $0.14 \pm 0.04$ & $9.60^{+0.77}_{-0.79}$ & $2.46^{+0.10}_{-0.10}$ & 4.11 & Sub-Neptune & 37 \\
TOI-1117 b & $5635 \pm 62$ & $0.97 \pm 0.01$ & $1.04 \pm 0.03$ & $0.14 \pm 0.04$ & $8.92^{+0.95}_{-0.96}$ & $2.43^{+0.13}_{-0.12}$ & 2.23 & Sub-Neptune & 38 \\
TOI-1235 b & $3925 \pm 94$ & $0.55 \pm 0.02$ & $0.58 \pm 0.02$ & $0.03 \pm 0.11$ & $6.12^{+0.61}_{-0.63}$ & $1.58^{+0.07}_{-0.07}$ & 3.44 & Super-Earth & 39 \\
TOI-1246 b & $5075 \pm 44$ & $0.81 \pm 0.01$ & $0.91 \pm 0.03$ & $0.08 \pm 0.02$ & $7.59^{+1.03}_{-1.03}$ & $3.18^{+0.06}_{-0.06}$ & 4.31 & Sub-Neptune & 14 \\
TOI-1246 c & $5075 \pm 44$ & $0.81 \pm 0.01$ & $0.91 \pm 0.03$ & $0.08 \pm 0.02$ & $8.52^{+1.22}_{-1.12}$ & $2.59^{+0.15}_{-0.09}$ & 5.90 & Sub-Neptune & 14 \\
TOI-1246 e & $5075 \pm 44$ & $0.81 \pm 0.01$ & $0.91 \pm 0.03$ & $0.08 \pm 0.02$ & $13.58^{+2.15}_{-2.15}$ & $3.71^{+0.28}_{-0.19}$ & 37.93 & Sub-Neptune & 14 \\
TOI-2196 b & $5718 \pm 22$ & $1.01 \pm 0.01$ & $1.05 \pm 0.03$ & $0.21 \pm 0.02$ & $25.61^{+1.28}_{-1.28}$ & $3.52^{+0.15}_{-0.15}$ & 1.19 & Sub-Neptune & 40 \\
\enddata
\tablecomments{
Stellar parameters are adopted from the homogeneous SWEET-Cat catalog. Planetary masses and radii are recalculated using the stellar parameters from SWEET-Cat. References for the original planetary parameters are provided in the last column. \\ 
{Planets marked with $^*$ indicate those where rescaling the planetary parameters could lead to changes in planet classification or yield physically implausible values. For these systems, the stellar and planetary masses are adopted from the original literature, while the stellar metallicities are taken from SWEET-Cat.}\\
{HD 213885 b (P = 1.01 days) is a borderline case, lying just above the adopted USP period threshold.} \\
References: 1. \cite{Hidalgo2020}; 2. \cite{Lamontagne2026}; 3. \cite{Barros2017}; 4. \cite{Azevedo_Silva2022}; 5. \cite{Eisner2021}; 6. \cite{Bonfanti2023}; 7. \cite{Orell-Miquel2023}; 8. \cite{Barros2023}; 9. \cite{Espinoza2020}; 10. \cite{Gillon2017}; 11. \cite{Luque2022}; 12. \cite{Bonomo2023}; 13. \cite{Mallorqu2023}; 14. \cite{Polanski2024}; 15. \cite{Barragan2022}; 16. \cite{Egger2024}; 17. \cite{Diamond-Lowe2022}; 18. \cite{Barragan2019}; 19. \cite{Lopez2019}; 20. \cite{AkanaMurphy2021}; 21. \cite{Nava2022}; 22. \cite{Barragan2023}; 23. \cite{Palle2019}; 24. \cite{Kosiarek2019}; 25. \cite{West2019}; 26. \cite{Nielsen2020}; 27. \cite{Diaz2020}; 28. \cite{Hoyer2021}; 29. \cite{Osborn2021}; 30. \cite{Osborne2024}; 31. \cite{Georgieva2023}; 32. \cite{Fridlund2020}; 33. \cite{Fridlund2024}; 34. \cite{Hawthorn2023a}; 35. \cite{Hawthorn2023b}; 36. \cite{Armstrong2023}; 37. \cite{Otegi2021}; 38. \cite{Lockley2025}; 39. \cite{Bluhm2020}; 40. \cite{Persson2022}.}
\end{deluxetable*}



\bibliography{sample701}{}
\bibliographystyle{aasjournalv7}

\end{document}